\documentclass[sigconf,natbib=true,nonacm]{acmart}

\usepackage{booktabs}
\usepackage{xcolor}
\usepackage{graphicx}
\usepackage{enumitem}
\usepackage{subcaption}
\newcommand{\ms}[2]{#1{\scriptsize$\,\pm\,$#2}}
\setcopyright{none}
\renewcommand\footnotetextcopyrightpermission[1]{}

\begin{document}

\title{Scaling Sequential Recommendation to Large Catalogs via Importance-Resampled Negatives}

\author{Gezheng Wen}
\affiliation{%
  \institution{Amazon}
  \city{Seattle}
  \state{WA}
  \country{USA}}

\author{Michael Cancino}
\affiliation{%
  \institution{Amazon}
  \city{Seattle}
  \state{WA}
  \country{USA}}

\author{Raviteja Anantha}
\affiliation{%
  \institution{Amazon}
  \city{Seattle}
  \state{WA}
  \country{USA}}

\author{Melissa Cha}
\affiliation{%
  \institution{Amazon}
  \city{Seattle}
  \state{WA}
  \country{USA}}

\author{Layne C. Price}
\affiliation{%
  \institution{Amazon}
  \city{Seattle}
  \state{WA}
  \country{USA}}

\begin{abstract}
Sequential recommender systems use a user's interaction history, such as clicks, views or purchases, to predict what the user will interact with next. They are commonly trained with a softmax that scores the observed next item against every other item in the catalog. For large catalogs containing millions of items, computing this full softmax is very expensive, so these models are usually trained against a small sample of negative items, i.e., other catalog items that the model learns to rank below the true next item. However, negatives drawn from a fixed distribution are usually too easy: the model already ranks them far below the target item, while informative hard negatives, which the model ranks near the top, are rarely sampled. In this paper, we present pool-and-resample training, where at each step, the model scores a large candidate pool without backpropagating through it, then samples the training negatives from that pool using importance resampling. The resulting loss is an importance-weighted approximation to the full softmax. We also propose rank-band, a resampling proposal that combines broad coverage of the pool with a small number of hard negatives. On two public e-commerce datasets, OTTO (1.86M items) and MegaMarket (1.66M items), pool-and-resample improves test Recall@20 over tuned gBCE by 18\% and 32\%, respectively. When given the same matrix-multiplication cost per training step, it also outperforms top-$k$ selection from the same pool. Compared with full softmax, it improves Recall@20 by 4--5\% while using less than a quarter of its training time, with MRR@20 comparable on OTTO and up to 5.4\% lower on MegaMarket. Rank-band matches the Recall@20 of the classical score-proportional proposal while remaining stable in performance across various learning rates.
\end{abstract}



\maketitle

\section{Introduction}

Recommender systems help users find items in catalogs far too large to browse, from products in online stores to videos and music~\citep{covington2016youtube,rendle2021item}. In many applications, a user's recent interactions provide the main signal for predicting what the user will interact with next. Sequential recommenders use this history to rank candidate items, which may then be passed to a downstream ranker or shown directly to the user. Training typically uses a full softmax over the whole catalog~\citep{rendle2021item}, which compares the observed next item with every other item in the catalog. For $R$ scored positions, $N$ items and $d$-dimensional item representations, this comparison costs $O(dRN)$ per training step. That cost is manageable on standard sequential-recommendation benchmarks, which contain a few thousand to a few tens of thousands of items~\citep{kang2018sasrec,wilm2023tron}, but not on production catalogs that are much larger, and often hold millions of items. For example, storing the scores for 6{,}400 positions and 1.86 million items alone requires 48\,GB of memory. Practitioners therefore replace the full softmax with a small sample of negative items, but at the scale of million-item catalogs, even hundreds of negatives expose the model to only a tiny fraction of the available items in the catalog. Model quality depends heavily on which negatives the model sees and how the loss corrects for the sampling.

The most common strategy uses a fixed proposal distribution to sample negatives, where the proposal assigns each catalog item a sampling probability, usually uniformly or according to its popularity in the training data. Sampled softmax then corrects for these sampling probabilities so that the loss approximates the full softmax. The method was first developed for large-vocabulary translation~\citep{jean2015large} and is now widely used in recommendation; for example, YouTube uses sampled softmax to train a candidate generator over millions of videos~\citep{covington2016youtube}. Two-tower retrievers apply similar corrections to in-batch negatives using estimated item frequencies~\citep{yi2019sampling}, combine them with uniform negatives~\citep{yang2020mixed}, and handle the positive item separately~\citep{khrylchenko2025logq}. In sequential recommendation, gSASRec trains SASRec~\citep{kang2018sasrec} with uniform negatives and the calibrated binary loss gBCE~\citep{petrov2023gsasrec}. Fixed proposals are inexpensive, but they do not adapt as the model learns. They tend to sample easy negatives that the model already ranks far below the target item, which makes the sampled loss a weaker approximation to the full softmax~\citep{blanc2018adaptive}.

Other approaches use the current model's scores to find more informative negatives. Hard-negative methods such as DNS~\citep{zhang2013dns}, AOBPR~\citep{rendle2014aobpr}, ANCE~\citep{xiong2021ance}, Facebook's embedding-based retrieval~\citep{huang2020ebr} and TRON~\citep{wilm2023tron} select items that the current model ranks highly, e.g., the top-$k$ items of a sampled pool in TRON. Because these methods do not correct for how the negatives are selected, their losses no longer provide an importance-corrected approximation to the full softmax. Focusing only on the highest-scoring negatives can also reduce retrieval accuracy because the optimal degree of hardness depends on the dataset and the target ranking metric, and some easy negatives are still needed to represent the broader catalog~\citep{huang2020ebr,shi2023dns}. Adaptive samplers combine model-dependent sampling with importance correction. They use kernels~\citep{blanc2018adaptive}, $n$-gram models~\citep{bengio2008adaptive}, item clusters~\citep{lian2024training}, inverted indexes~\citep{chen2025midx} or in-batch resampling~\citep{chen2022xir}. However, these methods either require a data structure that must be updated as the model changes during training, or restrict the candidate pool to the current batch. Memory-efficient methods such as RECE~\citep{gusak2024rece}, SCE~\citep{mezentsev2024sce} and Cut Cross-Entropy~\citep{wijmans2025cce} take another route. They compute a full or near-full loss using less memory, but the amount of computation still grows with the catalog size $N$. Evidence at large-catalog scale remains limited. On MegaMarket, for example, \citet{zhelnin2025cce} report that uniform-negative cross-entropy trails exact cross-entropy by 7.2\% in NDCG@10.

This work starts from a simple asymmetry in training cost. A negative that enters the loss requires a forward pass and two gradient products in the backward pass, which together cost about $6d$ matrix-multiplication FLOPs. In comparison, scoring a candidate only to decide whether to use it requires no backward pass and costs about $2d$ FLOPs. Hence, scoring is cheap enough to spend on many more candidates than the model trains on. When the matrix-multiplication cost per training step is fixed, the key question is how to divide it between scoring candidates and training on negatives. 

We propose pool-and-resample training, which spends most of the budget on forward-only scoring of a large candidate pool and reserves backpropagation for a small, more informative subset. We compare sampled methods under the same per-step FLOP budget, which covers $k$ gradient-carrying negatives per position plus an allowance for forward-only scoring (Section~\ref{sec:budget}). At each step, pool-and-resample (1) draws a large pool from a fixed mixture of uniform and popularity-weighted sampling, (2) scores the pool against every training position without tracking gradients, (3) resamples $k$ negatives per position according to a proposal over the pool, and (4) trains an importance-corrected sampled softmax using those negatives. The resampling estimator follows adaptive sampled softmax~\citep{blanc2018adaptive,chen2022xir}; the difference is where the candidates come from. Earlier adaptive samplers rely on a structure built from the item embeddings, such as a kernel approximation or clustering, which must be updated or rebuilt as the embeddings change. Our initial pool is drawn from a fixed distribution and hence does not need such structure, while the subsequent resampling still adapts to the current model scores. In addition to the classical score-proportional proposal~\citep{bengio2008adaptive,blanc2018adaptive}, we also propose a rank-band proposal, which places a probability floor over the whole pool and additional probability on highly ranked items. The floor keeps the importance weights bounded, while the hard draws focus training on competitive negatives~\citep{hesterberg1995defensive}.

We evaluate pool-and-resample on OTTO\footnote{\url{https://github.com/otto-de/recsys-dataset}, CC BY 4.0.} and MegaMarket\footnote{\url{https://www.kaggle.com/datasets/alexxl/megamarket}, CC BY 4.0.}~\citep{shevchenko2024variability}, two public e-commerce session datasets with more than a million items each. We compare it with the three baseline methods gBCE, top-$k$ selection from the same pool and full softmax, where every method is tuned at full scale and evaluated by ranking each target against the entire catalog. Pool-and-resample outperforms both sampled baselines and exceeds full softmax in Recall@20 while requiring a fraction of its training time.

Our contributions are threefold. (1) We introduce pool-and-resample training, a framework that allocates a fixed compute budget between scoring a large pool without gradients and backpropagating through $k$ negatives selected by importance resampling. Within this framework, we design a new rank-band proposal that balances broad coverage with hard negatives. (2) We conduct a full-scale evaluation on two catalogs containing 1.66 and 1.86 million items, with every method tuned at full scale and evaluated using exact full-catalog ranking. We show that importance-resampled training can exceed full softmax in Recall@20 while requiring a fraction of its training time. (3) Our ablations show that model-dependent resampling in pool-and-resample accounts for most of the improvement over fixed negative sampling, and importance correction provides a smaller but consistent additional gain. The rank-band proposal is less sensitive to the learning rate than score-proportional resampling.
\section{Methodology}
\subsection{Overview}
\label{sec:overview}

Let $\mathcal{V}$ be a catalog of $N$ items with embedding table $E\in\mathbb{R}^{N\times d}$, where $e_j$ denotes the embedding of item $j$. At each scored position $i$, a sequential encoder maps the preceding interactions in the session, called the session prefix, to a hidden state $h_i$. The score of item $j$ is $s_{ij}=\langle h_i,e_j\rangle$. A training step contains $R$ scored positions, each with an observed next item whose score is denoted by $s_i^+$. Full softmax normalizes this positive score against all $N$ catalog items, whereas pool-and-resample approximates the full-catalog normalizer in two stages: a weighted pool estimates the sum over the catalog, and weighted resampling selects the $k$ negatives that enter the loss. Formally, pool-and-resample minimizes the following loss:
\begin{equation}
\label{eq:loss}
\mathcal{L}_i = -s_i^+ + \log\Big(e^{s_i^+} + \sum_{m=1}^{k} u_{im}\, e^{s_{i j_{im}}}\Big),
\qquad u_{im}\propto\frac{w_{j_{im}}}{k\,q_i(j_{im})},
\end{equation}
where for each position $i$, the negatives $j_{i1},\ldots,j_{ik}$ are drawn with replacement from a proposal $q_i(j)$ over a pool $\mathcal{P}$. The pool items are scored with a forward pass only, i.e., without tracking gradients, and their scores are used only to select negatives. Each pool item $j$ has an importance weight $w_j$ that corrects for how the pool was sampled, and the factor $1/(kq_i(j_{im}))$ corrects for the subsequent resampling of item $j_{im}$ from the pool. Together, these factors correct for both stages of sampling. We rescale the $u_{im}$ of each position using H\'ajek self-normalization~\citep{hajek1971comment} so that $\sum_m u_{im}=\sum_{j\in\mathcal{P}}w_j$. The positive term $e^{s_i^+}$ is computed directly rather than estimated from samples~\citep{khrylchenko2025logq}, and any draw equal to the positive item is discarded.

\subsection{Pool-and-Resample Framework}
\label{sec:framework}

\subsubsection{Forward-Only Pool}
\label{sec:pool}
At each training step, we draw a pool $\mathcal{P}$ of $P$ items independently with replacement from a fixed distribution $\mu$ over the catalog, where $\mu(j)>0$ is the probability of drawing item $j$. Each draw $j$ receives the Horvitz--Thompson weight $w_j=1/(P\mu(j))$~\citep{horvitz1952generalization}, so the weighted pool estimates sums over the entire catalog. The pool is shared across the batch and scored against every position using forward passes only. For each position, the positive item and other items from the same session are excluded from its negatives because they may be legitimate next items.

\subsubsection{Proposal Distribution}
\label{sec:proposal}
For each position \(i\), the proposal \(q_i(j)\) assigns a sampling probability to each remaining item in the pool $\mathcal{P}$ and determines which items become the \(k\) negatives in the loss. We propose a rank-band proposal and compare it with the classical score-proportional one. Both proposals use the importance-weighting rule in Equation~\eqref{eq:loss}, so the loss remains an importance-weighted estimate of the softmax.

\paragraph{Rank-band proposal}
The rank-band proposal uses each pool item's estimated rank under the current model to determine its probability of being selected as a training negative. We estimate the full-catalog rank of item $j$ as:
\begin{equation}
\label{eq:rankband}
\begin{aligned}
\rho_{ij} &= 1+\sum_{l\in\mathcal{P}} w_l\,\mathbf{1}[s_{il}>s_{ij}],\\
q_i(j) &\propto \epsilon+\exp\!\Big(-\frac{\big(\log\max(\rho_{ij}/K,\,1)\big)^2}{2\sigma^2}\Big),
\end{aligned}
\end{equation}
where $\mathbf{1}[\cdot]$ is the indicator function, $\rho_{ij}$ captures the estimated number of catalog items that score above item $j$ at position $i$, and the leading one ensures that the highest-scoring item has rank 1. Each pool item $l$ that scores above $j$ contributes $w_l$ to this estimate as it represents approximately $w_l$ catalog items. The second line then uses $\rho_{ij}$ to define the proposal $q_i(j)$. Specifically, when $\rho_{ij}\le K$, the exponential term equals one, so items estimated to rank within the top $K$ receive the highest proposal weight. We call $K$ the band's anchor: the proposal is flat up to rank $K$ and decays beyond it. Beyond $K$, this weight decreases exponentially with $\log(\rho_{ij}/K)$, at a rate controlled by $\sigma$. The additive term $\epsilon$ gives every pool item a nonzero proposal weight, which helps maintain broad coverage and bound the importance weights. As a result, $q_i$ combines hard negatives near the top of the ranking with broader sampling across the pool, forming a defensive mixture of items in the pool~\citep{hesterberg1995defensive}.

\paragraph{Score-proportional proposal}
For comparison, score-proportional proposal assigns sampling probabilities according to
\[
q_i(j)\propto w_j e^{s_{ij}},
\]
where $w_j e^{s_{ij}}$ is item $j$'s contribution to the weighted pool estimate of the softmax normalizer. Thus, $q_i$ approximates sampling from the model's current full-catalog softmax and assigns more probability to items that the model scores highly. This approach is classical in adaptive sampled softmax~\citep{bengio2008adaptive,blanc2018adaptive} and is also used by recent samplers such as XIR~\citep{chen2022xir}. However, its concentration on high-scoring items has a potential drawback: under the importance-weighting rule, $w_j/q_i(j)$ is proportional to $e^{-s_{ij}}$, so a lower-scored item that is rarely sampled can receive a large weight when it is selected. Such draws can dominate the self-normalization step and reduce the effective sample size.

\begin{table*}[t]
\caption{Exact full-catalog R@20 and MRR@20 at $k=128$ and model width $d=64$ and $d=128$. lr is the selected Adam rate (OTTO / MegaMarket). Full softmax, an unconstrained reference, is run at $d=64$.}
\label{tab:main}
\small
\setlength{\tabcolsep}{3.2pt}
\resizebox{\textwidth}{!}{%
\begin{tabular}{@{}llcccccccc@{}}
\toprule
& & \multicolumn{2}{c}{OTTO validation} & \multicolumn{2}{c}{OTTO test week} & \multicolumn{2}{c}{MegaMarket validation} & \multicolumn{2}{c}{MegaMarket test} \\
\cmidrule(lr){3-4}\cmidrule(lr){5-6}\cmidrule(lr){7-8}\cmidrule(lr){9-10}
Method & lr & R@20 & MRR@20 & R@20 & MRR@20 & R@20 & MRR@20 & R@20 & MRR@20 \\
\midrule
\multicolumn{10}{@{}l}{\textit{$d=64$}} \\
gBCE~\citep{petrov2023gsasrec} & 2e-3 / 2e-3 & \ms{.3252}{.0010} & \ms{.1380}{.0009} & \ms{.3358}{.0010} & \ms{.1423}{.0007} & \ms{.2189}{.0009} & \ms{.0601}{.0001} & \ms{.2203}{.0003} & \ms{.0605}{.0004} \\
Pool top-$k$ & 5e-4 / 5e-4 & \ms{.3491}{.0024} & \ms{.1513}{.0016} & \ms{.3590}{.0004} & \ms{.1541}{.0028} & \ms{.1791}{.0075} & \ms{.0545}{.0023} & \ms{.1751}{.0042} & \ms{.0527}{.0013} \\
Pool-and-resample, rank-band & 5e-4 / 1e-3 & \ms{\textbf{.3894}}{.0007} & \ms{.1791}{.0011} & \ms{\textbf{.3976}}{.0004} & \ms{.1831}{.0007} & \ms{.2887}{.0003} & \ms{.0896}{.0003} & \ms{.2903}{.0003} & \ms{.0898}{.0002} \\
Pool-and-resample, score-prop. & 5e-4 / 1e-3 & \ms{.3893}{.0006} & \ms{.1801}{.0004} & \ms{.3971}{.0005} & \ms{\textbf{.1833}}{.0005} & \ms{\textbf{.2905}}{.0001} & \ms{.0916}{.0001} & \ms{\textbf{.2913}}{.0005} & \ms{.0920}{.0002} \\
Full softmax & 2.5e-4 / 1e-3 & \ms{.3770}{.0004} & \ms{\textbf{.1807}}{.0006} & \ms{.3818}{.0002} & \ms{.1828}{.0002} & \ms{.2777}{.0001} & \ms{\textbf{.0943}}{.0003} & \ms{.2773}{.0002} & \ms{\textbf{.0949}}{.0004} \\
\midrule
\multicolumn{10}{@{}l}{\textit{$d=128$}} \\
gBCE~\citep{petrov2023gsasrec} & 1e-3 / 1e-3 & \ms{.3617}{.0004} & \ms{.1692}{.0004} & \ms{.3717}{<.0001} & \ms{.1728}{<.0001} & \ms{.2450}{.0012} & \ms{.0690}{.0004} & \ms{.2471}{.0005} & \ms{.0692}{.0003} \\
Pool top-$k$ & 5e-4 / 5e-4 & \ms{.3977}{.0012} & \ms{.1848}{.0022} & \ms{.4045}{.0034} & \ms{.1882}{.0043} & \ms{.2566}{.0026} & \ms{.0780}{.0008} & \ms{.2562}{.0004} & \ms{.0779}{.0005} \\
Pool-and-resample, rank-band & 2.5e-4 / 1e-3 & \ms{\textbf{.4241}}{.0002} & \ms{\textbf{.2042}}{.0003} & \ms{\textbf{.4309}}{.0001} & \ms{\textbf{.2068}}{.0006} & \ms{\textbf{.3174}}{.0006} & \ms{.0978}{.0002} & \ms{\textbf{.3190}}{.0007} & \ms{.0983}{.0003} \\
Pool-and-resample, score-prop. & 2.5e-4 / 5e-4 & \ms{.4220}{.0002} & \ms{.2024}{.0003} & \ms{.4290}{.0001} & \ms{.2056}{.0006} & \ms{.3170}{.0005} & \ms{\textbf{.1009}}{.0001} & \ms{.3183}{.0003} & \ms{\textbf{.1014}}{.0002} \\
\bottomrule
\end{tabular}}
\end{table*}

\subsubsection{Compute Budget}
\label{sec:budget}

To compare methods fairly, we impose a common per-step ceiling on the matrix-multiplication FLOPs used for item scoring. We exclude the sequential encoder from this budget because it is shared across all methods. A score that enters the loss costs approximately $6d$ FLOPs, including its forward computation and two gradient products during backpropagation. In contrast, scoring an item only for negative selection costs approximately $2d$ FLOPs as it requires no backward pass. Therefore, for $R$ scored positions, $k$ negatives per position and a catalog of $N$ items, we set the per-step budget ceiling $C_{\max}$ as
\begin{equation}
\label{eq:compute-budget}
C_{\max}=6dR(k+1)+16dN,
\end{equation}
where the first term covers the positive item and the $k$ negatives whose scores carry gradients, and the second term is a catalog-side allowance for forward-only scoring, equal to eight passes of a single $d$-dimensional vector over the embedding table ($2dN$ FLOPs each). Note that the budget $C_{\max}$ is an upper bound rather than a target, so methods that do not use forward-only scoring may consume less computation.
\section{Experiments}

\subsection{Experimental Setup}

\subsubsection{Datasets}
\label{sec:data}

We evaluated on two public e-commerce session datasets with more than one million items each.
\begin{itemize}[leftmargin=*, itemsep=2pt, topsep=3pt, parsep=0pt]
    \item \textbf{OTTO} contains anonymized shopping sessions from the German online retailer OTTO, including clicks, cart additions and orders. Following TRON~\citep{wilm2023tron}, we retained only click events. The dataset provides four weeks of training sessions followed by a test week. For model selection, we used the final training week for validation. The resulting catalog contained 1.86 million items, with 12.9 million training, 1.8 million validation and 1.7 million test sessions.

    \item \textbf{MegaMarket}~\citep{shevchenko2024variability} contains user event logs from the online marketplace Megamarket. We followed the preprocessing of \citet{zhelnin2025cce}: we retained only views, removed items with fewer than five interactions and users with fewer than three interactions, removed consecutive views of the same item, and split each user's interactions into sessions when the gap between events exceeded 30 minutes. We also followed their global time split, i.e., the test period began at the 90th percentile of event timestamps and spanned approximately 11.6 days, while the validation period was the preceding interval of the same length. The resulting catalog contained 1.66 million items, with 6.3 million training, 0.8 million validation and 0.8 million test sessions.
\end{itemize}

\subsubsection{Baselines}
We compared pool-and-resample with three baseline methods.
\begin{itemize}[leftmargin=*, itemsep=2pt, topsep=3pt, parsep=0pt]
    \item \textbf{gBCE}~\citep{petrov2023gsasrec} samples $k$ negatives uniformly and uses a calibrated binary cross-entropy loss. Its calibration parameter $t\in[0,1]$ interpolates between standard binary cross-entropy ($t=0$) and full calibration to the softmax ($t=1$). We used the authors' default setting, $t=0.75$, and also evaluated $t\in\{0.5,0.9\}$. We chose gBCE because it was designed for SASRec trained with a few uniform negatives ~\citep{kang2018sasrec}, and it outperformed the other fixed-proposal losses in our preliminary screen on 5\% of OTTO sessions.
    \item \textbf{Pool top-$k$} selected the $k$ highest-scoring distinct items from the same pool used by pool-and-resample, but trained on them without importance correction. It applied TRON's negative-selection rule~\citep{wilm2023tron} under the same compute budget, which allowed us to isolate the effect of importance resampling.
    \item \textbf{Full softmax} computed exact cross-entropy over all $N$ catalog items. We computed it in item chunks and recomputed the scores during the backward pass, following Cut Cross-Entropy~\citep{wijmans2025cce}, but without its fused kernel. As full softmax recomputed all item scores during the backward pass, it cost approximately $8dRN$ matrix-multiplication FLOPs per training step. Hence, it exceeded the compute budget ceiling $C_{\max}$ defined in Equation~\eqref{eq:compute-budget}, and we treated it as an unconstrained reference.
    
\end{itemize}

\subsubsection{Training and Evaluation}
\paragraph{Negative-sampling configuration.}
We fixed $k=128$ negatives per position for all sampled methods, so that the gradient-carrying component of their item-scoring cost was the same. For the pool distribution $\mu$ defined in Section~\ref{sec:pool}, we used an equal mixture of uniform and popularity-weighted sampling:
\[
\mu(j)=\frac{1}{2}\frac{1}{N}
+\frac{1}{2}\frac{c_j^{0.75}}{\sum_l c_l^{0.75}},
\]
where $c_j$ was defined as one plus the number of times item $j$ appeared as a training target, and the exponent 0.75 was chosen to flatten the popularity distribution, following word2vec's negative sampling~\citep{mikolov2013distributed}. The uniform component kept every catalog item reachable, while the popularity component assigned more probability to items that frequently appeared as targets. 

The per-step compute budget in Section~\ref{sec:budget} determined the pool size. For pool-and-resample, we allocated 80\% of the $16dN$ catalog-side allowance in Equation~\eqref{eq:compute-budget} to forward-only pool scoring. As scoring a pool of $P$ items against $R$ positions needs $2dRP$ FLOPs, we set the pool size $P=\min(8{,}192,\lfloor6.4N/R\rfloor)$, where the cap of 8{,}192 was applied to bound max memory use. For the rank-band proposal in Section~\ref{sec:proposal}, we set $K=20$ to match the evaluation cutoff, $\sigma=1.2$ and $\epsilon=0.02$. We used these settings for both datasets and across model widths $d$.

\paragraph{Shared backbone and training.}
All methods used the same SASRec backbone~\citep{kang2018sasrec}, a widely used Transformer model for sequential recommendation. We followed TRON's configuration~\citep{wilm2023tron}: 2 layers, 1 attention head and a 50-click input window. We evaluated model widths $d=64$ and $d=128$ and trained each configuration for one epoch with Adam using batches of 128 sessions. For each seed, all methods used the same initialization, dropout randomness and batch order.

\paragraph{Learning-rate selection.}
We tuned the learning rate separately for each method, dataset and model width using validation R@20. We searched learning rates spaced by factors of two and expanded the range until the best-performing rate was neither the smallest nor the largest rate tested. After selecting the learning rate, we trained the final models on all sessions before the test period, including the validation sessions, and evaluated them once on the test period. For full softmax, the learning-rate search used one run per rate.

\paragraph{Evaluation protocol.}
For each evaluated position, we ranked every catalog item by the model's score and recorded the rank of the observed next item, without candidate sampling. Items tied with the observed item were ranked ahead of it, and items previously seen by the user remained in the candidate set. Following TRON~\citep{wilm2023tron}, we computed Recall@20 (R@20) and Mean Reciprocal Rank@20 (MRR@20). R@20 measured the fraction of positions where the observed item ranked among the top 20. MRR@20 assigned the observed item its reciprocal rank when it appeared in the top 20 and zero otherwise. Reported values were the mean $\pm$ SD over three seeds at the selected learning rate.

\begin{table}[t]
\caption{Ablations and learning-rate sensitivity at $d=64$ on validation. Panel (a) reports each ablation at its tuned learning rate; panel (b) varies the learning rate for the two resampling proposals.}
\label{tab:abl}
\begin{subtable}{\columnwidth}
\centering
\caption{Variants of the proposal.}
\label{tab:ablations}
\small
\setlength{\tabcolsep}{2.5pt}
\resizebox{\columnwidth}{!}{%
\begin{tabular}{@{}lcccc@{}}
\toprule
& \multicolumn{2}{c}{OTTO} & \multicolumn{2}{c}{MegaMarket} \\
\cmidrule(lr){2-3}\cmidrule(lr){4-5}
Variant & R@20 & MRR@20 & R@20 & MRR@20 \\
\midrule
Rank-band, anchor $K{=}20$ & \ms{.3894}{.0007} & \ms{.1791}{.0011} & \ms{.2887}{.0003} & \ms{.0896}{.0003} \\
Score-proportional & \ms{.3893}{.0006} & \ms{\textbf{.1801}}{.0004} & \ms{\textbf{.2905}}{.0001} & \ms{\textbf{.0916}}{.0001} \\
No H\'ajek normalization & \ms{.3894}{.0004} & \ms{.1793}{.0007} & \ms{.2889}{.0001} & \ms{.0895}{.0003} \\
No importance weights & \ms{.3772}{.0004} & \ms{.1791}{.0002} & \ms{.2764}{.0006} & \ms{.0836}{.0003} \\
\midrule
Flat ($\epsilon$ only) & \ms{.3324}{.0004} & \ms{.1445}{.0003} & \ms{.2322}{.0009} & \ms{.0670}{.0003} \\
Band only ($\epsilon{=}0$) & \ms{.2974}{.0105} & \ms{.1294}{.0029} & \ms{.1605}{.0041} & \ms{.0525}{.0014} \\
$\epsilon{=}0.2$ & \ms{.3592}{.0009} & \ms{.1605}{.0006} & \ms{.2595}{.0003} & \ms{.0765}{.0004} \\
\midrule
Anchor $K{=}1$ & \ms{.3772}{.0003} & \ms{.1750}{.0008} & \ms{.2774}{.0004} & \ms{.0847}{<.0001} \\
Anchor $K{=}5$ & \ms{.3834}{.0003} & \ms{.1764}{.0005} & \ms{.2833}{.0003} & \ms{.0870}{.0001} \\
Anchor $K{=}50$ & \ms{\textbf{.3904}}{.0005} & \ms{.1791}{.0002} & \ms{.2896}{.0002} & \ms{.0897}{.0003} \\
\bottomrule
\end{tabular}}
\end{subtable}

\smallskip
\begin{subtable}{\columnwidth}
\centering
\caption{R@20 on OTTO across learning rates.}
\label{tab:lr}
\small
\setlength{\tabcolsep}{3pt}
\begin{tabular}{@{}lcccc@{}}
\toprule
Learning rate & 2.5e-4 & 5e-4 & 1e-3 & 2e-3 \\
\midrule
Rank-band & \ms{.3887}{.0008} & \ms{.3894}{.0007} & \ms{.3885}{.0005} & \ms{.0067}{.0009} \\
Score-proportional & \ms{.3883}{.0003} & \ms{.3893}{.0006} & \ms{.2880}{.0872} & \ms{.0071}{.0005} \\
\bottomrule
\end{tabular}
\end{subtable}
\end{table}

\subsection{Experimental Results}

\subsubsection{Comparison with Sampled Losses}
Among the methods constrained by the common per-step FLOP budget, pool-and-resample achieved the highest test R@20 on both datasets and at both model widths (Table~\ref{tab:main}). At $d=64$, rank-band improved test R@20 over tuned gBCE by 18.4\% on OTTO and 31.8\% on MegaMarket. It also improved test MRR@20 by 28.7\% and 48.6\%, respectively. Score-proportional resampling produced similar R@20 gains of 18.2\% and 32.2\%. At $d=128$, both proposals retained these gains, improving test R@20 over gBCE by 15--16\% on OTTO and approximately 29\% on MegaMarket. Alternative gBCE calibration values did not close the gap: with $t=0.5$ or $t=0.9$, its validation R@20 remained 17--19\% below both proposals on OTTO and 25--27\% below them on MegaMarket. Overall, the improvements held across datasets, model widths and resampling proposals, rather than depending on one particular configuration.

To test whether the gains came simply from scoring a larger candidate pool, we compared rank-band with pool top-$k$. Both methods scored the same pool under the same compute budget, but pool top-$k$ was trained only on the $k$ highest-scoring items and applied no importance correction. At $d=64$, rank-band improved test R@20 over pool top-$k$ by 10.8\% on OTTO and 65.8\% on MegaMarket; at $d=128$, the improvements were 6.5\% and 24.5\%. Thus, access to the pool's hard negatives alone was not sufficient, likely because a loss built only from the highest-scoring items ignores the rest of the catalog, including mid-ranked items that could push the target out of the top 20. Pool-and-resample keeps such items in the loss by sampling broadly across the pool, and its importance weights make its loss a closer estimate of the full softmax.

\subsubsection{Comparison with Full Softmax}
At $d=64$, both pool-and-resample proposals improved test R@20 over full softmax by approximately 4--5\%. Their MRR@20 matched or slightly exceeded full softmax on OTTO, but was 3.0--5.4\% lower on MegaMarket. Hence, pool-and-resample improved the probability that the target appeared in the top 20, but this gain may not fully translate into better near-the-top ranking on MegaMarket.

Pool-and-resample also required substantially less training time. On one NVIDIA A10G, rank-band completed training in 1\,h 4\,min on OTTO, compared with 7\,h 46\,min for full softmax, i.e., a 7.2$\times$ speedup. On MegaMarket, it required 36\,min rather than 2\,h 29\,min, i.e., a 4.2$\times$ speedup. Thus, rank-band achieved higher Recall@20 while using approximately 14\% and 24\% of the full-softmax training time on the two datasets.

These results also reconcile our findings with earlier evidence that sampled training trails full softmax at this scale. \citet{zhelnin2025cce} found that cross-entropy with 1{,}023 uniform negatives trailed full cross-entropy by 7.2\% in NDCG@10 on MegaMarket. Similarly, the flat proposal examined in Section~\ref{sec:ablations}, which retained only rank-band's constant probability floor term $\epsilon$ in Equation~\eqref{eq:rankband} and resampled uniformly over the pool without using model scores, fell below full softmax in validation R@20 by 11.8\% on OTTO and 16.4\% on MegaMarket. In contrast, rank-band and score-proportional resampling, which both use the current model's scores to select negatives, matched or exceeded full softmax in R@20. These results suggest that sampled softmax over a broad pool alone was not enough to reach the full softmax; adding a few model-selected hard negatives helped close the gap.

\subsubsection{Ablations}
\label{sec:ablations}

Table~\ref{tab:ablations} separates the effects of importance correction, model-dependent resampling and the proposal design. Each comparison reports the relative change in validation R@20 against rank-band, the first row of Table~\ref{tab:ablations}. Its seed standard deviation was at most 0.2\%, so we treated differences below 0.5\% as ties.

\begin{itemize}[leftmargin=*, itemsep=2pt, topsep=3pt, parsep=0pt]
    \item \textit{Importance correction.}
    Removing the importance weights while keeping the same resampled negatives reduced R@20 by 3.1\% on OTTO and 4.3\% on MegaMarket. This implies that importance correction provides a consistent additional gain beyond model-dependent negative selection.

    \item \textit{Broad and hard negatives.}
    The rank-band proposal combines a constant probability floor with additional probability for highly ranked items (Equation~\eqref{eq:rankband}). To separate these components, we evaluated two proposal variants: (1) the flat proposal that keeps only the floor $\epsilon$ and assigns every pool item the same proposal probability, and (2) the band-only proposal that sets $\epsilon=0$ and uses only the rank-dependent term. Relative to rank-band, the flat proposal reduced R@20 by 14.6\% on OTTO and 19.6\% on MegaMarket, although it still exceeded gBCE in R@20 by 2.2\% and 6.1\%. Thus, the large importance-weighted pool alone helped only a little while the few model-selected hard negatives provided most of the gain. In contrast, the band-only proposal concentrating selection on highly ranked items performed even worse, reducing R@20 by 23.6\% and 44.4\% and falling below gBCE. When $\epsilon$ was increased to 0.2 i.e., shift nearly all proposal mass toward the probability floor, R@20 was reduced by 7.8\% and 10.1\%. Overall, these results show that broad catalog coverage was necessary, but the best performance came from combining it with a small number of hard negatives from the pool.

    \item \textit{Adaptive proposal choice.}
    Across datasets, validation and test periods, and model widths, rank-band and score-proportional resampling differed by less than 0.7\% in R@20 (Table~\ref{tab:main}). On MegaMarket, score-proportional resampling achieved 2.3--3.2\% higher MRR@20 than rank-band. Given their similar R@20, this indicates that score-proportional resampling tended to rank the targets higher within the top 20, providing a modest early-ranking advantage.

    \item \textit{Rank-band parameters.}
    Under our experimental settings, each pool item represented, on average, approximately $N/P\approx200$--$230$ catalog items, and typically only the highest-scoring pool item had an estimated rank within the top $K=20$. Although the probability floor $\epsilon$ accounted for approximately 97\% of the proposal mass and maintained broad catalog coverage, the rank-dependent band still supplied about four hard-negative draws among the 128 negatives. Performance was not sensitive to the precise value of the anchor $K$: changing it from 20 to 5 or 50 changed R@20 by at most 1.9\%, while only anchor $K=1$ that restricted the band to the very top of the ranking performed clearly worse (Table~\ref{tab:ablations}). Removing H\'ajek normalization changed R@20 by at most 0.1\% in the same ablations, indicating that it contributed little to the overall improvement.
\end{itemize}

\subsubsection{Learning-Rate Sensitivity}

Although the two pool-and-resample proposals achieved similar R@20, their optimization behavior differed. On OTTO at $d=64$, score-proportional resampling became unstable one doubling above its selected learning rate, whereas rank-band remained stable (Table~\ref{tab:lr}). This greater stability of rank-band is consistent with the role of the probability floor: prevent proposal probabilities from becoming too small and bound the importance weights (Equation~\eqref{eq:rankband}). We measured weight concentration using effective sample size, defined as the equivalent number of equally weighted negatives. Among the $k=128$ sampled negatives, rank-band achieved an effective sample size of approximately $95$--$100$ negatives ($0.74k$--$0.78k$), as compared with only $4$--$9$ negatives ($0.03k$--$0.07k$) for score-proportional resampling. Thus, rank-band distributes the importance weights across more negatives, which reduces the risk that a few negatives dominate the loss, and helps achieve its lower sensitivity to the learning rate.

\section{Conclusion}
Training sequential recommenders on large catalogs containing millions of items is challenging because full softmax is computationally expensive, while negative samples drawn from a fixed proposal are often too easy to provide a strong training signal. We propose pool-and-resample training, which scores a large candidate pool using forward-only passes and importance-resamples the negatives that enter the loss. This allows the model to train on more informative negatives while retaining an importance-weighted approximation to the full softmax. Across OTTO and MegaMarket, pool-and-resample improves R@20 over tuned gBCE by 15--32\%. At $d=64$, it improves R@20 over full softmax by 4--5\%, while rank-band trains 4.2--7.2$\times$ faster. Our ablations show that the model-dependent resampling in pool-and-resample contributes to most of the improvement over fixed negative sampling, while importance correction provides a smaller but consistent additional gain. Our rank-band proposal combining broad catalog coverage with a few hard negatives using bounded weights was observed to be less sensitive to the learning rate.

\section*{Generative AI Disclosure}

Generative AI tools assisted with code and with drafting and editing the text. The authors designed the study, ran and verified every experiment, wrote, revised and finalized the paper, and take full responsibility for its content.

\bibliographystyle{ACM-Reference-Format}
\bibliography{references}

\end{document}